# Bias-Tunable Single-Photodiode Computational Spectrometer

Endalamaw Ewnu Kassa[*], Ziv Glasser, Uttama K. Saint, Roi Yozevitch and Shmuel Sternklar

*Department of Electrical and Electronic Engineering, Ariel University, Ariel 40700, Israel*

[*]Corresponding author: endalama.kassa@msmail.ariel.ac.il

## Abstract

Computational spectrometers replace dispersive optics with detectors whose spectral responses are typically fixed at fabrication. Here we demonstrate that a single commercial germanium photodiode acts as an electrically reconfigurable spectral encoder when interrogated through its bias. Under continuous, unmodulated illumination, radio-frequency modulation of the reverse bias converts the wavelength-dependent photoresponse into a radio-frequency phase, an effect known as bias-modulated optoelectronic chromatic dispersion (OED). We find that the photocurrent sets the junction voltage and thereby places a window of maximum OED sensitivity. The DC bias shifts this window by 37 nm across the germanium absorption edge, as reproduced from the DC photoresponse with one fitted constant per frequency, whereas the modulation frequency raises its height sevenfold up to 5 MHz, saturating at 6.5–7.1 °/nm. Using these bias-frequency responses as a response matrix, Gaussian-process regression estimates single laser lines with a root-mean-square error of 0.102 nm against an optical spectrum analyser, and a deep ensemble identifies both centres of two lines separated by at least 2.5 nm in 99% of held-out measurements. Requiring neither optical modulation nor custom detector fabrication, the approach offers a route to compact, software-reconfigurable wavelength monitoring for optical communications and sensing.

Optical spectrometers are basic tools of chemical analysis, biomedical sensing and optical communication, but their gratings, interferometers and filter arrays limit how small and cheap they can be[1]. Computational spectrometers relax this limit: $M$ channels with distinct spectral responses encode the spectrum $\mathbf{s}$ as $\mathbf{y} = \mathbf{R}\mathbf{s} + \mathbf{n}$, and an algorithm recovers $\mathbf{s}$ from $\mathbf{y}$[1,2]. The response matrix $\mathbf{R}$ has been written into disordered photonic chips[3], photonic-crystal slabs[4], stratified waveguide filters[5], plasmonic gratings[6], multilayer thin films[7], diffractive and speckle elements[8,9], inverse-designed resonators[10] and integrated Fourier-transform interferometers[11–13], and recent designs reach metrological precision[14,15]. In all of these, $\mathbf{R}$ is fixed once the device is made.

Bias-tunable detectors remove the optical encoder, because their responsivity changes with an applied voltage[16,17]. Examples include black phosphorus[18], van der Waals and tunnel junctions[17,19–21], a compositionally graded p-n junction[22], organic photomultiplication detectors[23], tandem organic photodetectors[24] and memristive homojunctions[25]; tunable detectors can classify spectra in the sensor[26], and transient[27] or relaxation[28] dynamics add spectral information. These devices rely on engineered materials, and their voltages act on the static responsivity, so successive settings often give correlated responses[10].

A conventional photodiode already contains a spectral coordinate: depth. In germanium, the standard near-infrared detector of silicon photonics[29], the absorption coefficient falls by more than an order of magnitude across the direct-gap edge near 1,550 nm[30], so each wavelength generates carriers at a different depth[31]. Under intensity modulation this appears as a wavelength-dependent radio-frequency (RF) phase, known as optoelectronic chromatic dispersion (OED)[32]. OED has been used for wavelength monitoring[33,34], sensing[35,36], oscillators[37], on-chip monitoring[38] and machine-learning reconstruction[39,40] in several photodiode types[41–43], always with modulated light. We recently showed that OED also arises when the reverse bias is modulated instead, with the RF response shaped by carrier drift, displacement current and photocarrier screening of the junction field[44,45], and a concurrent preprint decodes the photocurrent waveform of an InGaAs photodiode under a large-amplitude bias sweep to locate up to three laser lines[46].

Here we turn bias-modulated OED into a computational spectrometer: one commercial germanium photodiode under unmodulated light, with a response matrix defined only by two electrical settings, the reverse bias and the modulation frequency. We report three results. First, the light-induced response at all wavelengths and biases collapses onto a single function of the junction voltage: the photocurrent sets the operating point of the detector. Second, this collapse yields a quantitative law for the sensitivity window, whose position follows from the DC photoresponse through one critical junction voltage and whose height is set by the phase of the light-induced current. Third, the electrical response matrix estimates one and two laser lines against an optical spectrum analyser (OSA), with calibrated uncertainties and an estimated noise limit.

# Results

## Electrical interrogation of an illuminated photodiode

Continuous-wave (CW) light illuminates the photodiode from the n side, and a bias tee adds an RF voltage $V_{\mathrm{RF}}\cos\Omega t$, with $\Omega = 2\pi f$, to the DC reverse bias $V_{\mathrm{B}}$ (Fig. 1). A vector network analyser (VNA) records the complex response $H = |H|e^{i\theta}$, and an oscilloscope records the DC voltage $V_{\mathrm{meas}}$ on the return path, which is set by the photocurrent (Methods).

Because the light is unmodulated, the photogeneration rate is constant and the RF voltage modulates the field in the depletion region. We interpret the response with the bias-modulated OED model[44], which is derived from the van Roosbroeck equations[31]. In this model, photogenerated holes accumulate in the depletion region and screen the junction field, so that the voltage across the illuminated junction is lower than the applied bias by a screening voltage $V_{\mathrm{scr}}$ that grows with the photocurrent; the terminal current is the sum of the drift current of the photocarriers in the modulated field and the displacement current that charges the junction capacitance[44]. Wavelength enters through the generation depth $1/\alpha(\lambda)$ and, through the photocurrent, through the screening of the junction voltage.

To isolate the light-induced part, the laser-off response $H_0$ was recorded at every bias and frequency and subtracted as a complex phasor, $H_{\mathrm{ph}} = H - H_0$. $H_0$ is the displacement current: it behaves as a capacitance of 2.97 pF at 1.0 V, constant within ±1% from 0.5 to 20 MHz, and its bias dependence gives $V_{\mathrm{bi}} = 0.31 \pm 0.03\,\mathrm{V}$ (Supplementary Fig. 1c and Methods), close to the 0.28 V obtained from capacitance-voltage measurements on a germanium p-n photodiode[44]. Reconstruction uses the full response $H$.

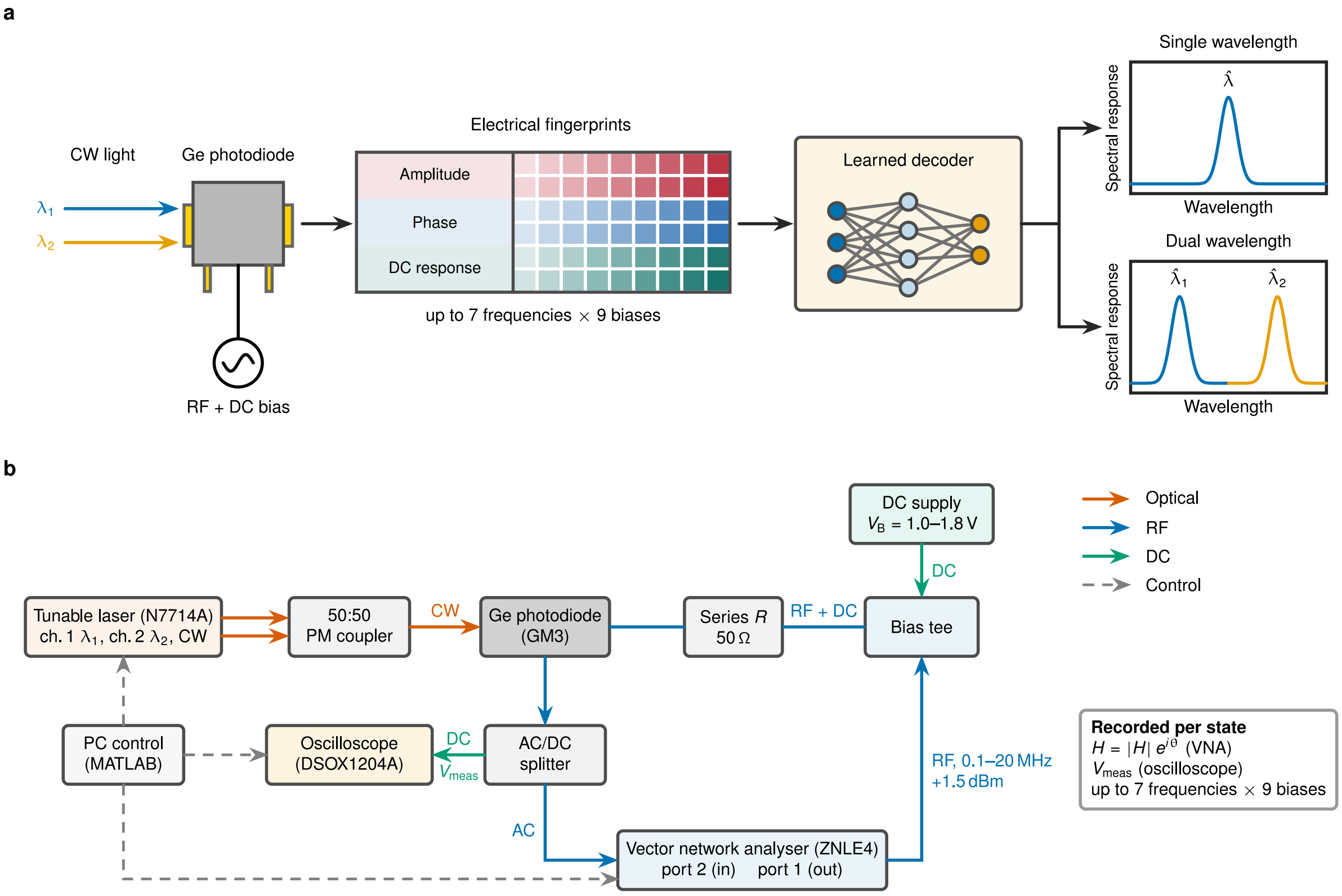

**Fig. 1 Bias-tunable computational spectrometer based on a single photodiode.** **a**, Concept. Unmodulated CW light at one or two unknown wavelengths illuminates a commercial Ge photodiode whose reverse bias carries an RF modulation. The RF amplitude $|H|$, RF phase $\theta$ and DC response $V_{\mathrm{meas}}$, recorded over a grid of biases and frequencies, form an electrical fingerprint that a learned decoder maps to the wavelength(s); spectral responses are schematic. **b**, Measurement system. A bias tee adds the VNA RF signal to the DC bias $V_{\mathrm{B}}$; an AC/DC splitter sends the RF response to the VNA and $V_{\mathrm{meas}}$ to an oscilloscope. PM, polarization-maintaining; PD, photodiode.

## Bias shifts the sensitivity window

Figure 2 shows $H_{\mathrm{ph}}$ at 0.1, 1 and 5 MHz (0.5, 3, 10 and 20 MHz in Supplementary Fig. 2). The amplitude falls across the absorption edge and with bias (Fig. 2a,d,g). The phase rises in a step across the edge, and a second step moves to shorter wavelengths with increasing bias (Fig. 2b,e,h). The OED sensitivity $S_{\mathrm{OED}} = \partial\theta / \partial\lambda$ is therefore concentrated in a window whose position is set by the bias (Fig. 2c,f,i).

This differs from light-modulated OED, in which the field is fixed, the generation is modulated and, for $\Omega\tau \ll 1$, $S_{\mathrm{OED}} \approx \Omega\, d\tau/d\lambda$ follows the wavelength dependence of the transit time $\tau$[32,44]. Under bias modulation the field is modulated and, through $V_{\mathrm{scr}}$, depends on wavelength. The light-induced response is described by an in-phase term $A$ and a term $Be^{i\vartheta}$ with phase $\vartheta$ relative to it (equation (4), Methods; Supplementary Fig. 1b). At wavelengths shorter than the absorption edge the photocurrent is large and $A$ dominates, so the phase stays near zero; at longer wavelengths $B$ dominates and the phase approaches $\vartheta$.

With this description, the phase is $\theta = \arg\left(A/B + e^{i\vartheta}\right)$; its derivative with respect to $\ln(A/B)$ is largest at $A = B$, where it equals $1/2\tan(\vartheta/2)$ in magnitude. The peak sensitivity is therefore

$$S_{\mathrm{OED}}^{\mathrm{peak}} \approx 1/2\tan\left(\frac{\vartheta}{2}\right)\left|\frac{d\ln(A/B)}{d\lambda}\right|. \tag{1}$$

Equation (1) separates a dynamic factor, the phase $\vartheta$, from a static factor, the rate at which a change of wavelength shifts the balance between the two terms.

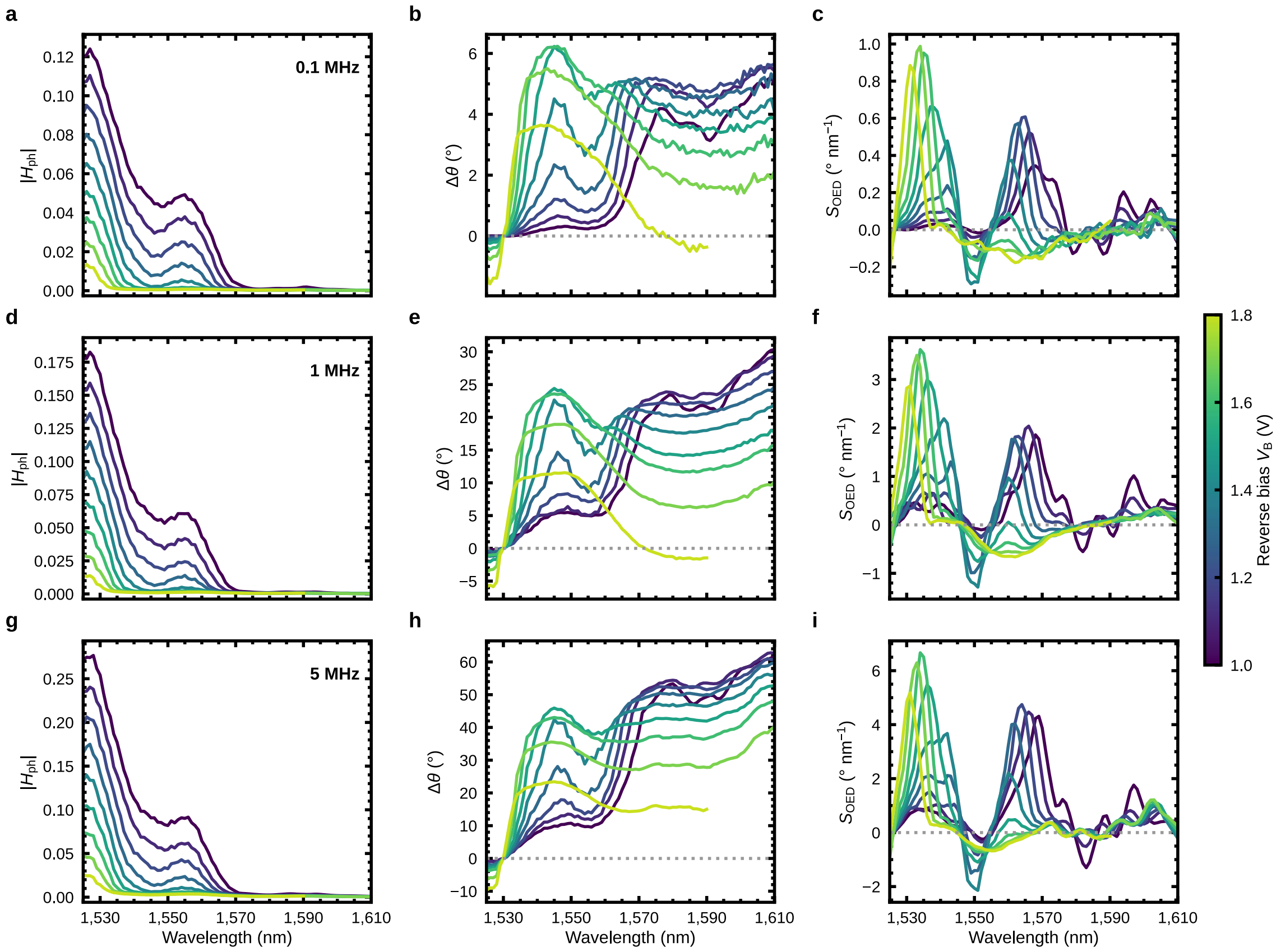

**Fig. 2 Light-induced spectral response of the bias-modulated photodiode.** Amplitude $|H_{\mathrm{ph}}|$ (**a**,**d**,**g**), phase $\Delta\theta$ relative to 1,530 nm (**b**,**e**,**h**) and OED sensitivity $S_{\mathrm{OED}} = \partial\theta/\,\partial\lambda$ (**c**,**f**,**i**) at 0.1, 1 and 5 MHz (top to bottom). $H_{\mathrm{ph}} = H - H_0$, with $H_0$ the laser-off response. Colour, reverse bias $V_{\mathrm{B}} = 1.0$–$1.8\,\mathrm{V}$. One acquisition per state ($n = 1$); $S_{\mathrm{OED}}$ after Savitzky-Golay smoothing (Methods).

The two electrical controls act on different factors of equation (1) (Fig. 3a-c). The bias raises the junction voltage, so a larger photocurrent, and hence stronger absorption, is needed to reach $A = B$: the window moves to shorter wavelengths. The window wavelength $\lambda^*$ stays at 1,561–1,569 nm up to 1.3 V, jumps by ≈20 nm between 1.3 and 1.4 V and reaches 1,530–1,531 nm at 1.8 V (Fig. 3a,d). The shift, 35–38 nm, is the same at all seven frequencies from 0.1 to 20 MHz (Supplementary Table 1). The frequency acts through $\vartheta$ and sets the height of the window: the peak $S_{\mathrm{OED}}$ rises about sevenfold, from 0.99 to 6.66 °/nm, between 0.1 and 5 MHz and saturates at 6.5–7.1 °/nm above (Fig. 3b,c and Supplementary Fig. 3a).

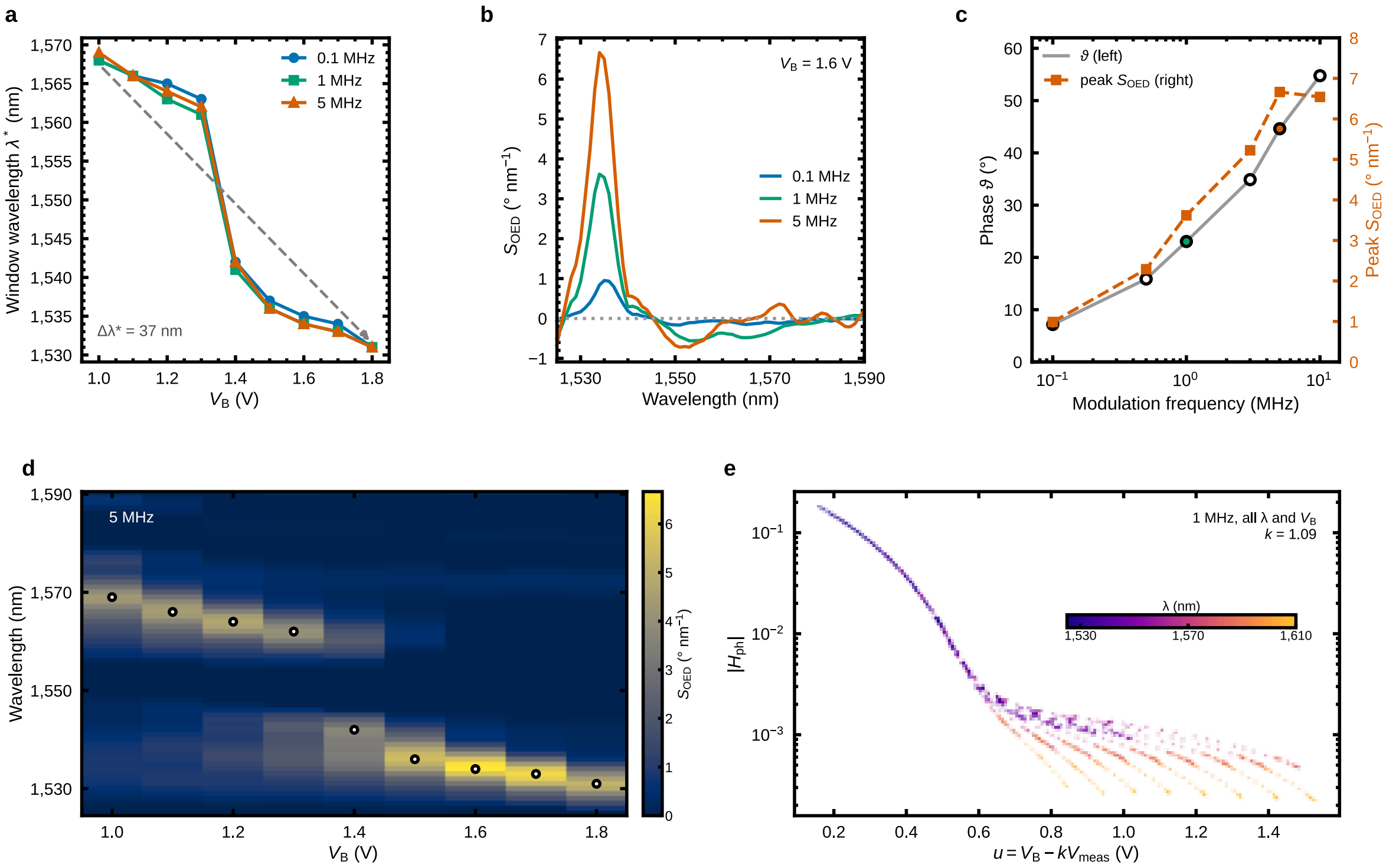

**Fig. 3 Electrically tunable sensitivity window.** **a**, Window wavelength $\lambda^*$ (maximum of $S_{\mathrm{OED}}$) versus reverse bias at 0.1, 1 and 5 MHz. **b**, $S_{\mathrm{OED}}(\lambda)$ at $V_{\mathrm{B}} = 1.6\,\mathrm{V}$: frequency sets the height of the window, not its position. **c**, Phase $\vartheta$ of the light-induced term (left; global fit, Methods) and peak $S_{\mathrm{OED}}$ (right) versus frequency. **d**, $S_{\mathrm{OED}}$ versus bias and wavelength at 5 MHz; circles, $\lambda^*$. **e**, $|H_{\mathrm{ph}}|$ at 1 MHz for 86 wavelengths (colour) and nine biases versus the effective junction bias $u = V_{\mathrm{B}} - kV_{\mathrm{meas}}$ ($k = 1.09$). $n = 1$ per state; fit parameters and standard errors in Supplementary Table 2.

## The photocurrent sets the operating point

The window position follows from the operating point of the illuminated junction. Two effects lower the junction voltage in proportion to the photocurrent: the screening voltage $V_{\mathrm{scr}}$ caused by photocarrier accumulation[44] and the drop $I_{\mathrm{ph}}R_{\mathrm{tot}}$ across the total series resistance of the bias circuit (Fig. 1b). Because $V_{\mathrm{meas}} = I_{\mathrm{ph}}R_m$ is read on the load $R_m$ of the return path, and $V_{\mathrm{scr}}$ grows linearly with $I_{\mathrm{ph}}$ to first order, both effects are proportional to $V_{\mathrm{meas}}$, and one effective junction bias describes the operating point,

$$u = V_{\mathrm{B}} - kV_{\mathrm{meas}}, \qquad k = \frac{R_{\mathrm{tot}}}{R_m} + k_{\mathrm{scr}} \geq 1, \qquad V_j \approx V_{\mathrm{bi}} + u, \tag{2}$$

where $k_{\mathrm{scr}}$ is the screening voltage per unit $V_{\mathrm{meas}}$. Plotted against $u$, the amplitudes for all 86 wavelengths and nine biases fall on one curve spanning nearly three decades (Fig. 3e and Supplementary Fig. 5). Three independent estimates, from the collapse, the window law below and a global fit of the complex response, agree on k ≈ 1.1 (Supplementary Table 2). We adopt $k = 1.09$; because $R_m$ was not measured, the circuit and screening contributions are not separated (Supplementary Note 1). Wavelength and bias thus act mainly through the junction voltage, which differs strongly between wavelengths: at 1.0 V and 5 MHz, $u = 0.08\,\mathrm{V}$ at 1,525 nm, where the junction is almost unbiased, but 0.85 V at 1,610 nm (Supplementary Fig. 4).

The in-phase term changes exponentially with the junction voltage, $A = G_0 e^{-u/V_e}$ ($V_e = 77$–185 mV; Supplementary Table 2), consistent with the DC differential conductance $\partial V_{\mathrm{meas}}/\,\partial V_{\mathrm{B}}$ (Supplementary Fig. 5d), and $B$ is proportional to the photocurrent, $B = \kappa V_{\mathrm{meas}}$. The static factor of equation (1) then becomes $d\ln(A/B)/d\lambda \approx (k/V_e)\,\partial V_{\mathrm{meas}}/\,\partial\lambda$ (Methods): the window height follows the slope of the photocurrent spectrum, amplified by $k/V_e \approx$ 6–14 $\mathrm{V}^{-1}$. The balance $A = B$ occurs at a critical junction voltage $u_c = V_e \ln(G_0/\kappa V_{\mathrm{meas}})$, nearly constant because $V_{\mathrm{meas}}$ enters only logarithmically, so the window lies at the wavelength whose photocurrent brings the junction to $u_c$:

$$V_{\mathrm{B}} - k\,V_{\mathrm{meas}}(\lambda^*, V_{\mathrm{B}}) = u_c. \tag{3}$$

With the measured $V_{\mathrm{meas}}(\lambda, V_{\mathrm{B}})$ and $k = 1.09$, one constant per frequency, $u_c = 0.59$, 0.56 and 0.57 V at 0.1, 1 and 5 MHz, reproduces $\lambda^*$ at all nine biases with root-mean-square deviations of 0.8, 0.5 and 0.6 nm (Supplementary Fig. 8a,b and Supplementary Note 5). Equation (3) accounts for Fig. 3a: more bias requires more photocurrent, so the window moves to shorter wavelengths (tuning rates in Methods); a plateau of the photocurrent spectrum between 1,540 and 1,560 nm (Supplementary Fig. 1a) gives two solutions at 1.4 V, 1,542 and 1,555 nm, hence the jump; and $u_c$ hardly depends on frequency, which therefore changes the height of the window but not its position. A field-induced (Franz-Keldysh) shift of the germanium absorption edge moves the absorption tail to longer wavelengths as the bias increases, opposite to the observed shift, and therefore cannot produce it (Supplementary Note 2 and Supplementary Table 3).

The frequency sets the phase of the light-induced term: a fit at each frequency gives $\vartheta$ rising from 7° at 0.1 MHz to 45° at 5 MHz and 63° at 20 MHz (Fig. 3c and Supplementary Table 2). Up to 5 MHz the peak $S_{\mathrm{OED}}$ grows in proportion to $\vartheta$ (ratio 0.14–0.16 $\mathrm{nm}^{-1}$; Fig. 3c), as equation (1) implies for small $\vartheta$; above 5 MHz it saturates. The microscopic origin of the frequency dependence of $\vartheta$ is not resolved by the present data. Subtracting the junction capacitance at the estimated illuminated junction voltage instead of the applied bias lowers $\vartheta$ to 3.5–9.6° (Supplementary Note 3), so part of the $B$ term may arise from a light-induced change of the junction capacitance; $\vartheta$ is therefore an effective phase of the light-induced response. The window position is robust to the analysis choices tested; the absolute peak $S_{\mathrm{OED}}$ varies with them by up to a factor of 2.7 (Supplementary Note 3 and Supplementary Table 4).

## Single-wavelength spectral reconstruction

We used the bias-frequency responses as the response matrix and recorded 36 OSA-referenced laser lines between 1,530 and 1,565 nm in two acquisition blocks (block 1: 0.1, 0.4, 0.8, 1 and 3 MHz; block 2: 5 and 10 MHz), each at nine biases (Methods and Supplementary Table 5). Fifty-five states with a non-vanishing, smoothly varying response remained (Supplementary Fig. 6). The decoder is an ensemble of the ten best Gaussian-process regressors (GPRs)[47], selected by nested cross-validation with interleaved wavelength folds. Against the OSA, it estimates the line wavelength with a root-mean-square error (RMSE) of 0.102 nm (95% confidence interval 0.084–0.116 nm), a mean absolute error of 0.085 nm and a largest error of 0.175 nm (Fig. 4a-d). The 95% predictive intervals contain 35 of 36 lines (Fig. 4f). The RMSE remains 0.100–0.111 nm for four to nine outer folds (Supplementary Table 6). Ridge regression (0.332 nm) and support-vector regression (0.337 nm) leave systematic residuals, showing that the map from electrical fingerprint to wavelength is nonlinear (Fig. 4b,c). Adding the 5 and 10 MHz states, where the sensitivity window is highest, halves the error of a GPR trained on block 1 alone (0.203 nm), although averaging over independent acquisitions may also contribute.

These errors describe interpolation within one measurement campaign; because the absolute response drifts between campaigns, the decoder is currently calibrated in each campaign (Supplementary Note 4). Measurement noise is unlikely to be the limiting factor: with the phase noise of the characterization data (0.04–0.5° per state), the Cramér-Rao bound for one line over the 63 states is 0.03 nm (median; Supplementary Fig. 8c and Supplementary Note 5). This bound assumes independent white noise and is optimistic, but it indicates that drift between acquisitions, not noise, is the main limitation.

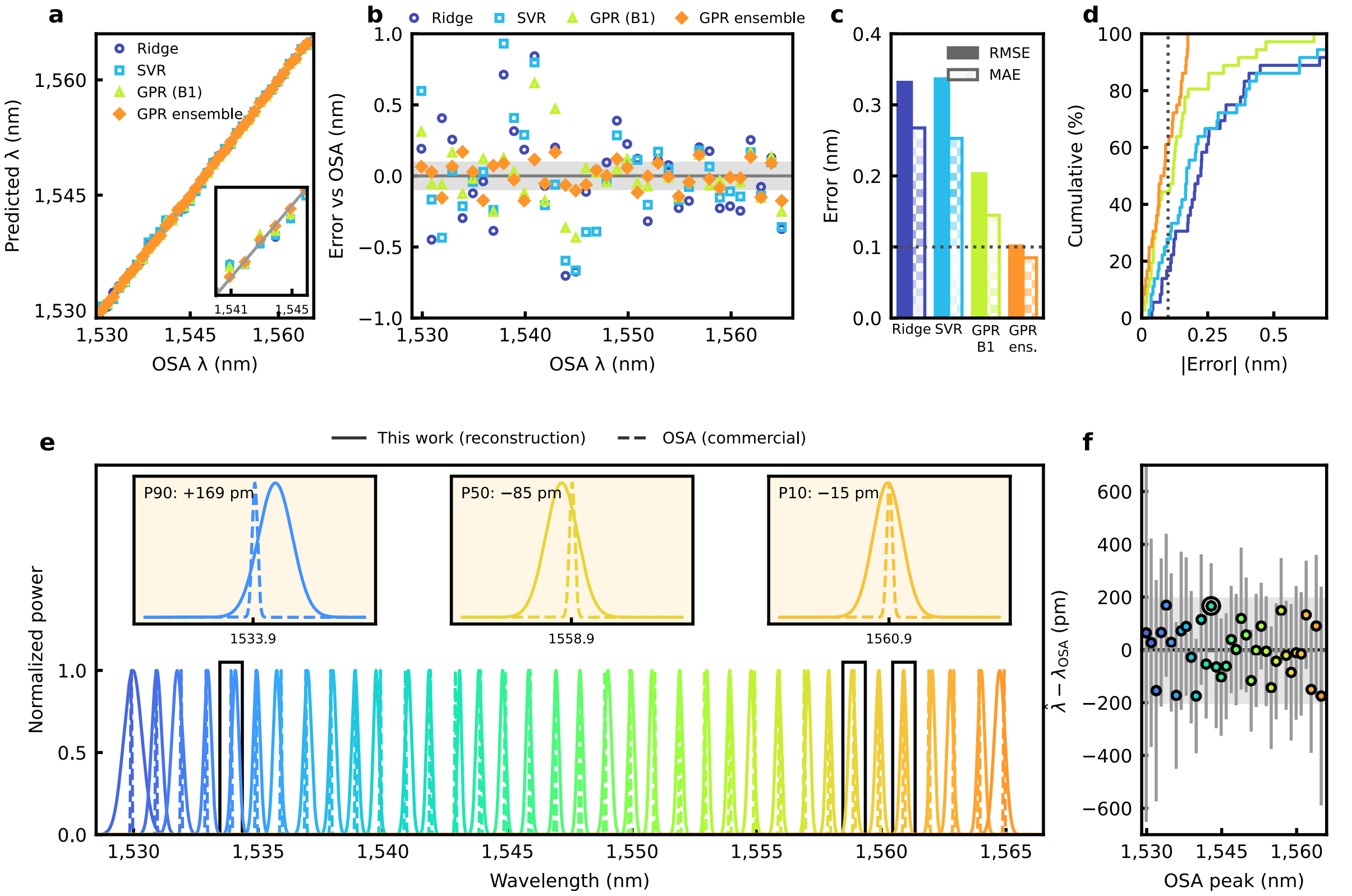

**Fig. 4 Single-wavelength reconstruction referenced to an OSA** ($n = 36$ lines; out-of-fold predictions). **a**, Predicted versus OSA wavelength for ridge regression, support-vector regression (SVR), a GPR trained on one acquisition block (B1) and the nested GPR ensemble. **b**, Error versus wavelength; band, ±0.1 nm. **c**, RMSE (filled) and mean absolute error (hatched). **d**, Cumulative distribution of the absolute error. **e**, Reconstructed (solid; width, predictive uncertainty, not line shape) and OSA (dashed) spectra; insets, lines at the 10th, 50th and 90th error percentiles. **f**, Error with 95% predictive intervals, mean bias (dashed) and Bland-Altman limits of agreement (shaded). RMSE confidence interval from 2,000 bootstrap resamples.

## Dual-wavelength spectral reconstruction

Two simultaneous lines share one operating point, $u = V_{\mathrm{B}} - k[V_{\mathrm{meas}}(\lambda_1) + V_{\mathrm{meas}}(\lambda_2)]$, so each line changes the response to the other and the decoder must be trained on measured line pairs. Two independently tuned laser channels were stepped over 1,530–1,565 nm on a 0.5 nm grid at three power settings and recorded at 45 states (0.1–3 MHz, nine biases; this dataset predates the 5–20 MHz characterization), giving 4,900 measurements of 2,554 pairs (Methods). An ensemble of five residual multilayer perceptrons[48] was trained with the data split by unique pair[49], so that repeated measurements of a pair never appear in both the training and test sets, and was evaluated once on 734 measurements of 383 held-out pairs.

Against the OSA, the RMSEs are 0.83 nm for $\lambda_1$ and 0.60 nm for $\lambda_2$ (pair-cluster bootstrap 95% intervals 0.68–0.99 and 0.48–0.74 nm; Fig. 5a and Supplementary Table 7), including the seven coincident measurements; excluding them ($\Delta\lambda > 0$, $n = 727$), they are 0.78 and 0.51 nm. The median centre error, 0.2–0.4 nm, hardly depends on the line separation, except for coincident lines (Fig. 5b), so the ratio of separation to error sets how closely spaced two lines can be identified. We count both centres as identified when each estimate lies closer to its own line than to the midpoint between the lines ($|e_i| < \Delta\lambda/2$). This holds in 17% of the measurements at $\Delta\lambda = 0.5\,\mathrm{nm}$, 53% at 1 nm and 98.9% at $\Delta\lambda \geq 2.5\,\mathrm{nm}$ (643 of 650; Fig. 5c; representative examples in Fig. 5d). The criterion concerns line centres, not optical resolution; both centres lie within 1 nm of the OSA in 86% and within 0.5 nm in 53% of the measurements with $\Delta\lambda \geq 2.5\,\mathrm{nm}$.

Repeated measurements of one pair scatter about as much as the error of their mean (medians 271 and 243 pm; Fig. 5f), so a large part of the error is random; averaging the repeats of each pair lowers the RMSEs to 0.69 and 0.58 nm (Supplementary Table 7). The ensemble also indicates unreliable readings without a reference: its error rises monotonically with the spread of its members (Fig. 5g), and conformal 95% intervals calibrated on the validation set contain 95.0% and 95.1% of the test errors (Supplementary Fig. 7). Shuffling the RF-phase or RF-amplitude features raises the validation RMSE by 1.6 and 1.2 nm, whereas shuffling $V_{\mathrm{meas}}$ raises it by only 0.1 nm (Fig. 5e). The decoder therefore relies mainly on the electrically interrogated RF response rather than on the DC responsivity used by other bias-tunable detectors; because the DC voltage is correlated with the RF amplitude through the operating point, this test measures the information it adds, not its total information.

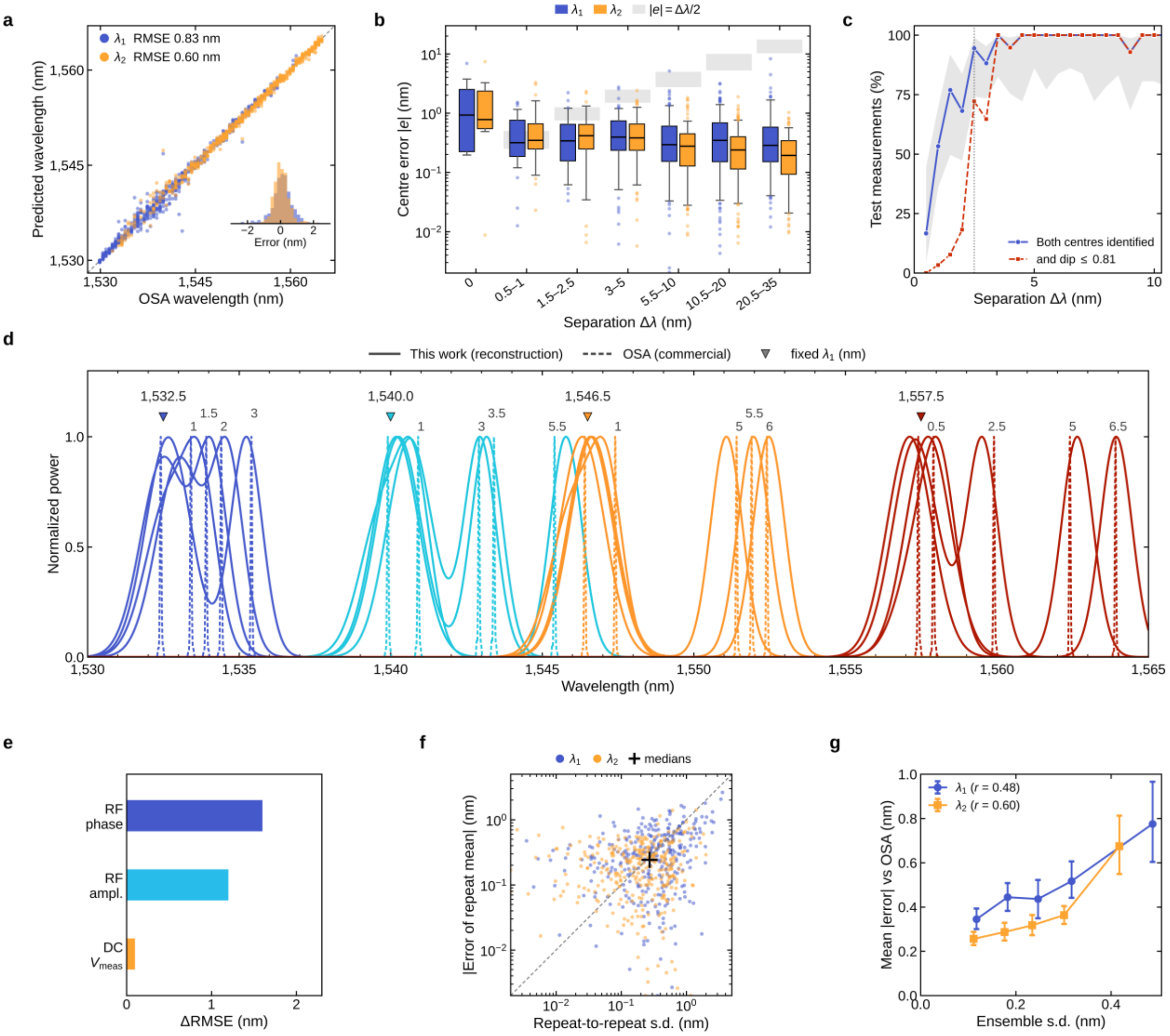

**Fig. 5 Two-wavelength reconstruction** (734 test measurements of 383 held-out pairs; reference, OSA). **a**, Predicted versus OSA wavelength; inset, error distributions. RMSE includes the 7 coincident ($\Delta\lambda = 0$) measurements; for $\Delta\lambda > 0$ ($n = 727$), 0.78 nm ($\lambda_1$) and 0.51 nm ($\lambda_2$). **b**, Centre error versus line separation (boxes, interquartile range and median; whiskers, 5th–95th percentiles; $\Delta\lambda = 0$, coincident lines); shaded bars, identification limit $|e| = \Delta\lambda/2$. **c**, Fraction of measurements with both centres identified (shading, Wilson 95% interval; dashed, also with a resolved dip $\leq 0.81$); for $\Delta\lambda \geq 2.5$ nm (dotted line), 98.9% (643/650). **d**, Representative reconstructions for four fixed $\lambda_1$ (▼, nm), each with $\lambda_2$ at four held-out positions (16 pairs, all identified; numbers, $\Delta\lambda$ in nm). Each spectrum is the sum of two Gaussians at the predicted centres with $\sigma = 0.74$ and 0.52 nm (calibrated 95% intervals/1.96; uncertainty, not line shape), normalized to the peak; dashed, OSA spectra of the two channels (recorded separately). At $\Delta\lambda \leq 1$ nm the Gaussians merge into one peak although both centres are correctly assigned; resolution is given in **c**. **e**, Permutation importance of each observable family. **f**, Error of the repeat mean versus repeat-to-repeat standard deviation (314 pairs, $\Delta\lambda \geq 2.5$ nm; +, medians, 271 and 243 pm). **g**, Mean absolute error versus ensemble standard deviation (quintiles; bars, bootstrap 95% intervals). In **a**, **b**, **f** and **g**, blue and orange denote $\lambda_1$ and $\lambda_2$; in **d** and **e**, colours identify the $\lambda_1$ groups and the observable families.

# Discussion

Bias-interrogated OED differs from most single-detector spectrometers in three respects (Table 1). It needs no modulator: the light is unmodulated, whereas light-modulated OED requires a modulator or a modulated source[32,33,39]. Its response matrix is defined by bias and frequency settings selected in software, with no custom material or fabrication, unlike bias-tunable detectors based on engineered junctions[17–20,22–24]; the concurrent InGaAs study[46] shares these two features but decodes the photocurrent waveform of a large bias sweep. And its sensitivity can be steered: the bias moves the window by 37 nm and the frequency scales its height, with a quantitative law for both. The peak sensitivity, 2.29 °/nm at 0.5 MHz and 5.2 °/nm at 3 MHz, also exceeds the 0.62 and 4.13 °/nm reported for light-modulated[32] and bias-modulated OED[44] at the same frequencies, although devices, optical powers and analysis differ (Supplementary Note 3). The single-line error, 0.102 nm RMSE and 0.085 nm MAE, is the lowest in Table 1; the closest OED implementations report MAEs of 0.15 nm[39] and 0.40 nm[46] over a wider band.

| Work | Detector | Custom device | Light modulated | Spectral control (readout) | Band | peak-λ error | Resolution[a] |
| --- | --- | --- | --- | --- | --- | --- | --- |
| *Bias- or gate-tunable static responsivity* | | | | | | | |
| Yuan[18] | black phosphorus | yes | no | DC (gate, bias) | 2–9 µm | n.r. | n.r. |
| Yoon[17] | $MoS_2/WSe_2$ junction | yes | no | DC (bias) | 405–845 nm | 0.36 nm | ≈3 nm |
| Deng[19] | 2D heterostructure | yes | no | DC (gate) | 1.15–1.47 µm | n.r. | ≈20 nm |
| Uddin[20] | vdW tunnel diode | yes | no | DC (bias) | 500–1,600 nm | ≈2 nm | n.r.[b] |
| Wang[22] | AlGaAs/GaAs graded junction | yes | no | DC (bias) | 480–820 nm | 0.30 nm | 10 nm |
| He[23] | organic photo-multiplication PD | yes | no | DC (bias) | 400–760 nm | n.r. | <5 nm |
| Schrickx[24] | tandem organic PD | yes | no | DC (bias) | 400–1,000 nm | 0.18 nm[c] | 1 nm |
| *Detector dynamics* | | | | | | | |
| Min[27] | perovskite photodiode | yes | switched | transient response | 350–750 nm | classifi-cation[d] | n.r. |
| Du[28] | $MoS_2$ homojunction | yes | no | amplitude, relaxation (gate) | n.r. | n.r. | 1.2 nm |
| *Optoelectronic chromatic dispersion (OED)* | | | | | | | |
| Glasser[32] | Ge photodiode | no | yes | RF phase | near 1,560 nm | n.a.[e] | n.a. |
| Kassa[39] | Ge p–n photodiode | no | yes | RF amplitude, phase, DC (frequency) | 1,530–1,610 nm | 0.38 nm (RMSE)<br>0.15 nm (MAE) | ≈3.3 nm |
| Saint[44] | Ge p–n photodiode | no | no | RF phase (bias) | C+L band | n.a.[e] | n.a. |
| Yozevitch[46] | InGaAs PIN photodiode | no | no | current waveform (bias sweep) | 1,530–1,610 nm | 0.40 nm[f] (MAE) | ≈1 nm |
| **This work** | **Ge p–n photodiode** | **no** | **no** | **RF amplitude, phase (bias × frequency)** | **1,530–1,565 nm** | **0.102 nm (RMSE)<br>0.085 nm (MAE)** | **2.5 nm[g]** |

**Table 1 Comparison with single-detector computational spectrometers.** Peak-λ error: error of reconstructed single lines against a reference; the error metric is given in parentheses where the work states it (RMSE, root-mean-square error; MAE, mean absolute error), and values without a metric are quoted as reported. Resolution: [a] smallest separation of two lines reported as resolved, as defined in each work; the definitions differ (width of a reconstructed line, visual separation of two peaks, or a statistical criterion), so values are indicative. [b] A 1-nm pair is shown, without a stated criterion. [c] Over 604–616 nm. [d] Classification of discrete wavelengths (100%), not a continuous estimate. [e] Single-line wavelength monitors that report a sensitivity or minimum detectable shift instead (3,460 ps/nm, ref. 32; 4.13 °/nm and 3.6 pm, ref. 44). [f] One line; 0.27–0.32 nm for two and three lines. [g] Both centres within $\Delta\lambda/2$ of the OSA peaks in 98.9% of 650 held-out measurements with $\Delta\lambda \geq 2.5$ nm. n.r., not reported; n.a., not applicable; DC, static photocurrent; PD, photodetector.

The operating-point law gives design rules. The window lies where the photocurrent brings the junction to $u_c$ (equation (3)), so its tuning range is set by the steep part of the photocurrent spectrum; absorbers with other band edges, such as silicon or InGaAs[41,46], would place it elsewhere. The law predicts that a higher optical power moves the window to longer wavelengths at fixed bias, and that calibrating in terms of $u$ rather than $V_B$ should transfer between sessions and power levels, the most direct route to removing the per-campaign calibration. The window height saturates above 5 MHz; the junction design, which sets the screening and the carrier transport[42,44], is the natural parameter for engineering it.

This work reports single- and dual-wavelength reconstruction in the C band; broadband and arbitrary spectra remain to be demonstrated. The physics of the junction sets what the electronics can read: the wavelength fixes the depth at which carriers are generated[30], the RF bias probes how they are collected, and the balance of the junction and photocurrent terms opens a window that the bias moves across the band according to one operating-point law. Reading the states spanned by this window, an unmodified photodiode without an optical modulator locates single lines to 0.102 nm, identifies line pairs at least 2.5 nm apart in 98.9% of held-out measurements and flags its own unreliable readings. This suits applications in which compactness, reconfigurability and compatibility with existing detectors matter more than broadband coverage, such as tracking a few laser lines, verifying tunable-laser settings and monitoring multi-line sources[33,34]. Germanium photodiodes are the standard detectors of silicon photonics[29], so the principle can be transferred to waveguide-coupled detectors and to arrays of independently biased pixels for in-sensor spectral processing[16,26], and functions so far demonstrated with modulated light, such as fibre Bragg grating interrogation[33], could be added to existing receivers through the detector bias alone. More broadly, the results show that the bias of an ordinary photodiode is not only an operating condition but also a spectral control parameter.

# Methods

## Device and measurement

The device was a commercial germanium p-n photodiode (GM3, GPD Optoelectronics; active diameter 0.1 mm, maximum capacitance 1 pF at 10 V), illuminated from the n side by CW light from a tunable laser (N7714A, Keysight) through a polarization-maintaining coupler, with one laser channel for the characterization and single-line data and two for the two-line data. The optical power at the photodiode was about 1 mW for the characterization and single-line data. A bias tee added the RF output of a VNA (ZNLE4, Rohde & Schwarz; +1.5 dBm, intermediate-frequency bandwidth 10 Hz) to the DC reverse bias $V_{\mathrm{B}}$, applied through a 50 Ω series resistor. An AC/DC splitter sent the RF response to VNA port 2, which recorded $H = |H|e^{i\theta}$, and the DC voltage $V_{\mathrm{meas}}$, which increases monotonically with the photocurrent, to an oscilloscope (DSOX1204A, Keysight); the resistance of this DC load was not measured. Because the RF drive is not small compared with $V_{\mathrm{B}} = 1.0$–1.8 V, the weak-modulation assumption of the bias-modulated OED model[44] is only approximately satisfied. The laser-off response $H_0$ was recorded at every bias and frequency; its phase gives an instrument delay of 9.13 ns, and the RF circuit was not otherwise de-embedded, which affects absolute phases but not $S_{\mathrm{OED}}$, $\lambda^*$, $\vartheta$ or the reconstruction. Reconstruction wavelengths were referenced to an OSA (86142A, Hewlett-Packard; resolution bandwidth 0.06 nm), whose peaks differed from the laser set points by $-0.091 \pm 0.004$ nm.

## Datasets and analysis

The characterization dataset covers 86 wavelengths (1,525–1,610 nm, 1 nm steps), nine biases (1.0–1.8 V) and seven frequencies (0.1–20 MHz), one acquisition per state; records with $|V_{\mathrm{meas}}| < 50\,\mathrm{mV}$ were excluded. The single-line dataset comprises 36 OSA-referenced lines (1,530–1,565 nm) at nine biases in two acquisition blocks (0.1–3 MHz and 5–10 MHz); 55 states remained after removing those with amplitude below $10^{-3}$. The two-line dataset contains 4,900 measurements of 2,554 pairs on a 0.5 nm grid at five frequencies (0.1–3 MHz), nine biases and three laser powers, giving 405 features ($|H|$, $\theta$, $V_{\mathrm{meas}}$); the pairs were recorded in a raster sequence, so acquisition order is correlated with $\lambda_1$ and $\lambda_2$ ($r = 0.64$ and 0.60) (Supplementary Table 5). Phases were unwrapped along wavelength, smoothed with a nine-point, second-order Savitzky-Golay filter[50] and differentiated to give $S_{\mathrm{OED}}$; $\lambda^*$ is the maximum of $S_{\mathrm{OED}}$ over 1,525–1,575 nm. At each frequency, the light-induced response was fitted over all wavelengths and biases to the empirical two-term model, motivated by the drift and displacement currents of the bias-modulated OED model[44]:

$$H_{\mathrm{model}} = e^{i\phi_0}\left[A + B\,e^{i\vartheta}\right] + H_{\mathrm{res}}, \qquad A = G_0\,e^{-u/V_e}, \quad B = \kappa\,V_{\mathrm{meas}}, \quad u = V_{\mathrm{B}} - kV_{\mathrm{meas}}, \tag{4}$$

where $\phi_0$ is the instrument phase and $H_{\mathrm{res}}$ a small offset (Supplementary Table 2). From equation (4), $d\ln(A/B)/d\lambda = (k/V_e - 1/V_{\mathrm{meas}})\,\partial V_{\mathrm{meas}}/\partial\lambda \approx (k/V_e)\,\partial V_{\mathrm{meas}}/\partial\lambda$, because $k/V_e$ exceeds $1/V_{\mathrm{meas}}$. Differentiating equation (3) gives the tuning rate $d\lambda^*/dV_{\mathrm{B}} = (1 - k\ \partial V_{\mathrm{meas}}/\partial V_{\mathrm{B}})/(k\ \partial V_{\mathrm{meas}}/\partial \lambda)$: $-35$ and $-22\,\mathrm{nm\,V^{-1}}$ at 1.0 and 1.7 V, of the same order as the measured $-23$ and $-28\,\mathrm{nm\,V^{-1}}$. For the window law, $u_c$ was chosen at each frequency to minimize the root-mean-square deviation from the measured $\lambda^*$ ($k = 1.09$). An abrupt-junction fit of the laser-off capacitance, $C_j \propto (V_{\mathrm{B}} + V_{\mathrm{bi}})^{-1/2}$, gives $V_{\mathrm{bi}} = 0.31 \pm 0.03\,\mathrm{V}$ (a model parameter; residual ±0.6%) and 1.06 pF at 10 V, close to the datasheet maximum. The Cramér–Rao bound is $\delta\lambda_{\mathrm{min}} = [\sum_i (S_i/\sigma_i)^2]^{-1/2}$, with $S_i$ the smoothed sensitivity and $\sigma_i$ the residual phase noise of state $i$ (Supplementary Note 5). Robustness to loading, capacitance change and smoothing is reported in Supplementary Note 3.

## Reconstruction and evaluation

For single lines, a Gaussian-process regression (GPR) ensemble[47] was selected by nested cross-validation: within five outer folds of interleaved wavelengths, feature blocks, input representations, kernels and feature selection were ranked by four-fold inner cross-validation, and the ten best models were averaged (predictive variance of the equal-weight mixture). Ridge and support-vector regression served as baselines. Errors are pooled out-of-fold predictions against the OSA, with 95% confidence intervals from 2,000 bootstrap resamples of lines. For two lines, an ensemble of five residual multilayer perceptrons[48] predicted the centre and separation of each pair (Huber loss, AdamW, early stopping; Supplementary Table 8). The data were split by unique pair into training, validation and test sets (70/15/15%; 3,431, 735 and 734 measurements) to avoid leakage between repeats[49]; scalers were fitted on training data, and the test set was evaluated once. Two-line confidence intervals use bootstrap resampling of pairs, prediction intervals are conformal-style intervals from validation residuals[51] with empirical coverage, identification fractions carry Wilson 95% intervals, and permutation importance shuffles one observable family at a time. Two-line mean absolute errors are 0.51 and 0.38 nm; the median error of the worse line at $\Delta\lambda \geq 2.5\,\mathrm{nm}$ is 0.47 nm; between the lowest and highest quintiles of ensemble spread, the mean error rises from 0.35 to 0.78 nm for $\lambda_1$ and from 0.26 to 0.68 nm for $\lambda_2$ (correlation 0.48 and 0.60). Sample sizes are $n = 36$ lines and $n = 734$ test measurements.

## Acknowledgements

The authors acknowledge the Electro-Optics Laboratory at Ariel University for providing the laboratory facilities, equipment and technical resources used in this research.

## Funding

This research was supported by the Israel Science Foundation (Grant No. 1215/26).

## Author contributions

**Endalamaw Ewnu Kassa**: Conceptualization, Methodology, Software, Validation, Formal analysis, Investigation, Data curation, Visualization, Writing - original draft, Writing - review & editing.

**Ziv Glasser**: Conceptualization, Methodology, Investigation, Resources, Validation, Writing - review & editing.

**Uttama K. Saint**: Methodology, Validation, Formal analysis, Writing - review & editing.

**Roi Yozevitch**: Conceptualization, Methodology, Software, Supervision, Writing -review & editing.

**Shmuel Sternklar**: Conceptualization, Methodology, Investigation, Validation, Resources, Supervision, Project administration, Writing -review & editing.

## Competing interests

The authors declare that they have no known competing financial interests or personal relationships that could have appeared to influence the work reported in this paper.

# Data availability

All data supporting the findings of this study will be made available on request.

# Code availability

All code used in this study will be made available on request.

# Additional information

**Supplementary information** accompanies this paper. **Correspondence and requests for materials** should be addressed to E.E.K.